\documentclass[12pt,twoside,a4paper,amsmath,amssymb,apsmy,showkeys,showpacs,nofootinbib]{revtex4}

\usepackage[cp1251]{inputenc}
\usepackage[russian,english]{babel}
\usepackage[left=2.5cm, right=2.5cm, top=2.5cm, bottom=2.2cm, bindingoffset=0cm]{geometry}

\usepackage[T2A]{fontenc}

\usepackage{subfig}
\usepackage{graphicx}
\usepackage{graphics}
\usepackage{epsfig}
\usepackage{float}
\usepackage{multirow}
\usepackage{bigstrut}
\usepackage{latexsym}
\usepackage{array}
\usepackage{dcolumn}
\usepackage{bm}

\begin{document}

\thispagestyle{myheadings}

\title{Baryon junction as a gluon source of multiparticle production
}

\author{E.S. Kokoulina}
\email{kokoulina@jinr.ru}
\affiliation{Joint Institute for Nuclear Research, Joliot-Curie str., 6 
	Dubna, Moscow region, Russia, 141980 and
	GSTU, Prospect Octiabria, 48,
	Gomel, Belarus, 246746 }

\author{Y. Shousha}
%\email{yara.shousha@alexu.edu.eg}
\affiliation{Alexandria University, 22 El-Gaish Rd, Al Azaritah WA Ash Shatebi, Bab Sharqi, Alexandria Governorate, Egypt 5424041}

\begin{abstract}
Despite the shutdown of Relativistic Heavy Ion Collider, physicists continue to analyze the data obtained from it . However, Monte Carlo generators are unable to explain the significant presence of a large number of nucleons in the mid-rapidity region. The standard quark model predicts their predominance in the beam direction. Attempts to introduce possible changes based on modifications to this model lead to the understanding that carriers of baryon number are a so-called "baryon junction," the nature of which is determined by gluons.
In this paper, we propose one possible approach to addressing this and other problems, providing a natural explanation for them within the framework of a gluon-dominance model. Although this approach stands somewhat apart from the generally accepted and well-documented picture of strong interactions, it does not contradict it; on the contrary, it helps resolve a number of conflicting results by drawing upon perturbative QCD while also accounting for experimental data that lie outside its scope. This approach allows us to naturally explain the formation of a QGP droplet through the fusion of a sufficient number of gluonic jets formed from baryon-junctions during stopping.

\end{abstract}


\maketitle

\section{Introduction}
It is essential for physicists to participate in international conferences, where they can gain a wealth of new information that they might otherwise overlook. Thus, through my participation in the International Symposium on Multiparticle Dynamics (ISMD 2026) and thanks to the efforts of BNL staff member Prithwish Tribedy, I learned about research being conducted by a group led by Zhangbu Xu \cite{Ven,Khar,Jun1,Jun2,Jun3,Jun4,Jun5,Jun6,Jun7,Jun8}. This work immediately captured my interest, as it focuses on investigating the partonic structure of the nucleon, specifically, of its gluonic component. It was a fascinating journey into the unknown, which made me look at seemingly ordinary things in a new way. 

Their research was prompted by discrepancies between the predictions of various event generators and the results of experiments at the RHIC accelerator. One such issue arose from the difficulty in explaining the enhanced production of baryons in the mid-rapidity region; the standard quark model, by contrast, predicts an excess of these particles in the beam direction.

It is worth noting that, in seeking to resolve this contradiction, they were joined by theorists whose models provide an explanation for this excess. An alternative approach emerged at the very beginning of the QCD development \cite{Ven}. In this picture, the three valence quarks of a baryon are linked by a Y-shaped junction of gluon fields that carry the baryon number.  

In 2004, lattice QCD studies were conducted to understand the structure of baryons \cite{Born}. To this end, the forces and the distributions of color flux in a three-quark system were investigated within the framework of full QCD by using the maximally Abelian gauge at both zero and finite temperatures. Although it proved difficult to determine whether the long-range potential follows a $\Delta $- or $Y$-shaped configuration, the distribution of the color-electric field and the action density clearly showcased a Y-shaped geometry (Fig. \ref{fig0}, left). The authors note that the measured density has a bump in the center, while the $\Delta $–Ansatz density has a dip. This comparison gives further support to the Y–Ansatz.

Physicists are convinced of the proton's stability since the time of baryogenesis in the early Universe, as well as the conservation of its baryon number. According to the standard quark model, each valence quark carries 1/3 of the proton's total baryon number. The role of valence quarks in this model in explaining the processes of strong interactions is considered dominant. Feynman diagrams include them as the primary sources of hadron production, despite the fact that their mass is estimated at several MeV compared to the mass of the proton itself. Gluons, which account for significantly more, are barely mentioned.

In 1984, while a postgraduate student (E.K), I read a preprint of Peter Carruthers \cite{Curr} dedicated to the desertron (SSC), in which he (prophetically!) called it ''a gluon factory``. He also bitterly compared soft interactions with the ''ugly duckling`` of high-energy physics: ''It is likely that hadronic collisions in the deca-TeV energy range will create highly excited gluon clouds which evolve in an unknown way to large numbers of hadrons.``  This comparison has stuck in my mind. Therefore, a new alternative approach to proton structure, related to the baryon-junction, intrigued me.

In my subsequent research on multiple processes, I made a point of keeping a close watch on the gluon component that the prevailing view at the time practically overlooked. This led me to develop the gluon dominance model. It didn't happen at once; the foundations for it were laid in the two-stage model (TSM) \cite{GDM1,TSM}, which arose from the study of electron-positron annihilation, the most studied process in quantum chromodynamics. These studies were then continued in the "Thermalization" experimental project, which searched for collective phenomena in proton-proton interactions in the high-multiplicity region at the U-70 accelerator in Protvino \cite{GDM2,GDM3,GDM4,NPCS24,ISMD25}.

Before starting this experiment, I (E.K.) was asked to make predictions about the behavior of topological cross sections in the high-multiplicity region. It was also known that Monte Carlo generators underestimated these cross sections by three orders of magnitude at the maximum number of particles detected. The two-stage multiparticle production model that we constructed describes quark and gluon jets, taking into account their hadronization. However, proton collisions create a rather complex environment, different from a vacuum, in which, along with valence quarks, numerous gluons appear.

The modification of TSM for describing proton interactions made it possible to describe the data and confirm the active role of gluons in hadronic interactions. The second section of this article defines the fundamental principles, concepts, and gives results obtained by applying TSM to $e^+e^-$ annihilation. The third section presents a modified TSM, called the gluon dominance model (GDM). Finally, the fourth section analyzes this model and its relationship to the baryon junction within a proton or neutron.

\section{TSM and $e^+e^-$ annihilation}
To construct a model of multiple production, we, my supervisor in graduate school, Slava Kuvshinov, and I (E.K.) drew upon the works of K.~Konishi, A.~Ukawa, G.~Veneziano \cite{KUV} and A.~Giovannini \cite{Gio} who successfully described the evolution of quark and gluon jets within the perturbative regime of QCD \cite{QCD}, accounting for three elementary events: quark bremsstrahlung, gluon splitting, and the production of a quark-antiquark pair by a gluon. A.~Giovannini used the technique, which is based on Markov stochastic processes. Notably, the resulting parton distribution within a quark jet was found to coincide with a negative binomial distribution (NBD or Polya-Egenberger) which is widely used to describe experimental data.

Quantum chromodynamics \cite{QCD} has gradually displaced many phenomenological models, including those that had been quite successful. Some physicists continue to develop them; the Regge-pole model is one such example. At the same time, describing concrete high-energy interactions in QCD proves difficult because perturbation theory cannot be applied to the hadronization stage when quarks and gluons transform into observable hadrons.

\begin{figure}[H]
	\leavevmode
	\centering
	\includegraphics[angle=0, width=0.4\textwidth]{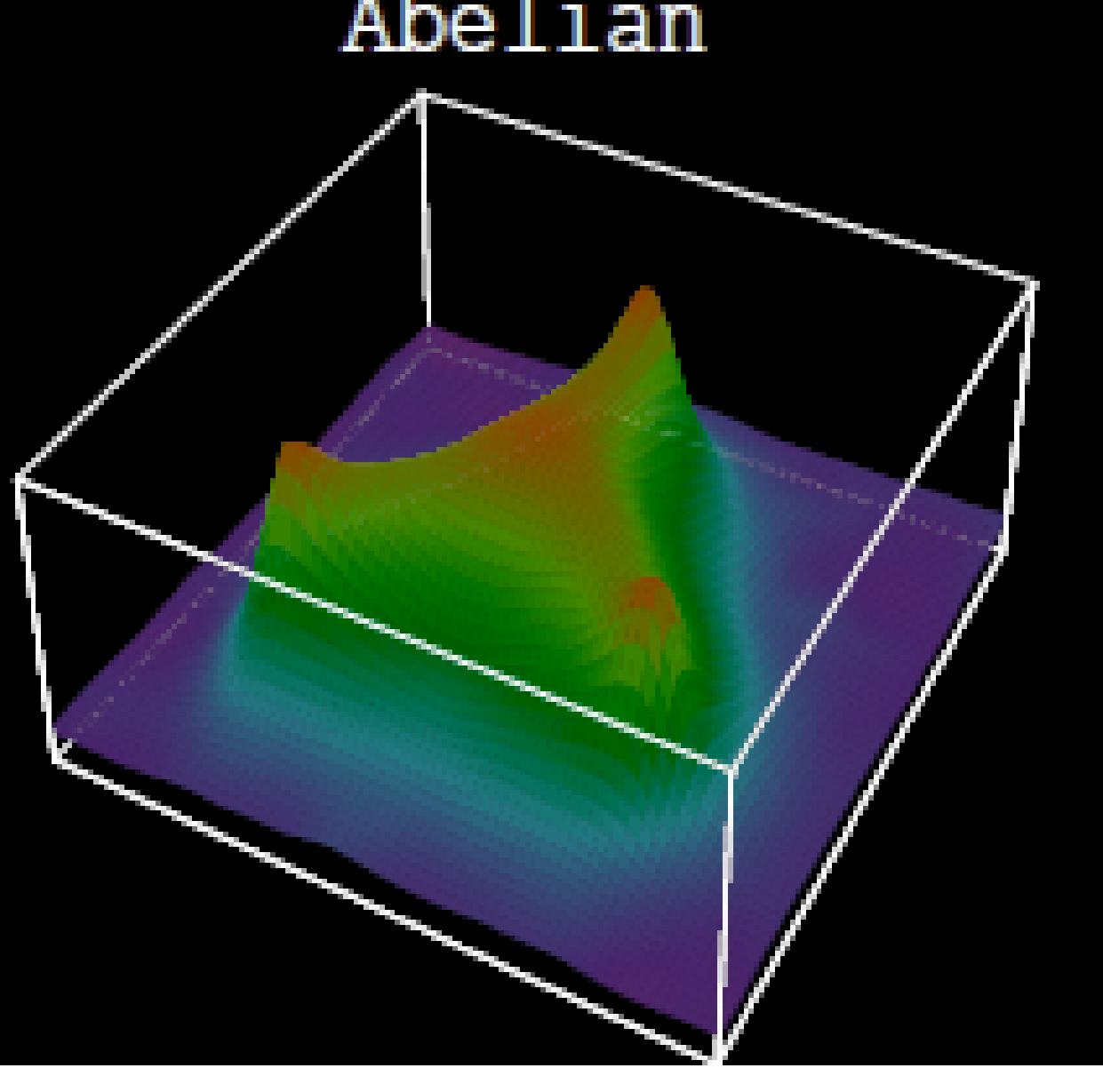}
	\hspace{20pt}
	\includegraphics[angle=0, width=0.4\textwidth]{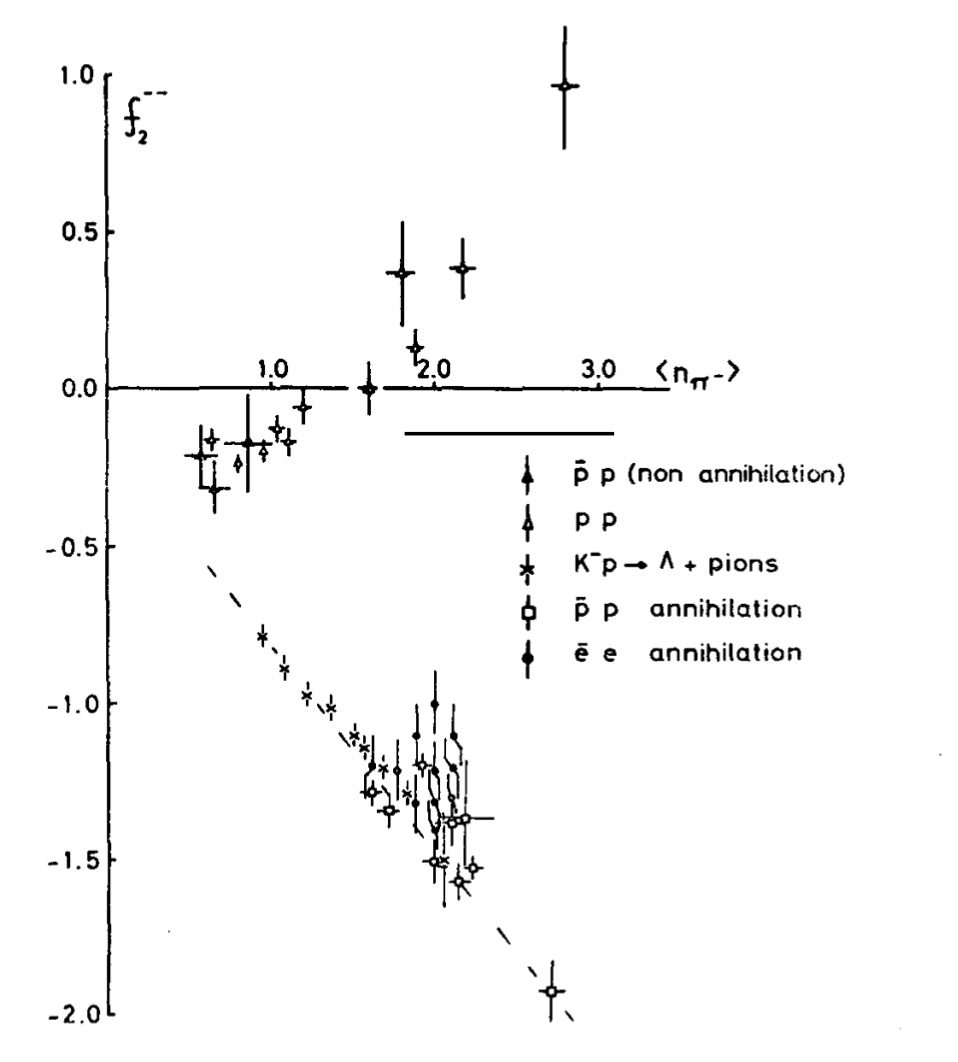}
	\caption{(Left) The abelian action density of the 3Q system in full QCD \cite{Born}. (Right) Experimental values of $f_2$ as a function of the average multiplicity of negative particles $\overline n_{-}$ for annihilation and non-annihilation processes \cite{Rush}.} 
	\label{fig0}
\end{figure}

To overcome this problem, we turned to experimental data, in particular, to the second correlated moment
\begin{equation}
	\label{eq}
	f_2 = D_2 -\overline n = \overline {n(n-1)} -\overline n^2,
\end{equation}
where $\overline n$ and $D_2$ are an average multiplicity and variance, the upper bar means averaging. The dependence of the second correlation moment $f_2$ on the average multiplicity of secondary negative particles, measured in different collisions ($pp$, $p\bar p$, $pK^-$, $e^+e^-$, and others), is shown in Figure \ref{fig0}, on the right \cite{Rush}. At low multiplicity, with growth of energy (multiplicity), $f_2$ moves toward negative values. Then it reaches a certain minimum value and changes direction, crossing zero, into the region of positive values. In  $pp$ interactions this transition occurs at significantly lower energies.
To construct a multiparticle production model, we chose the process of electron-positron annihilation. Unlike hadron collisions, where a significant parton background is present, this process occurs in a vacuum through the formation of a virtual photon or $Z^0$ boson with the production of a quark-antiquark pair. At high energies, in accordance with QCD, the following elementary events are possible: quark bremsstrahlung, gluon splitting, and the creation of a quark pair by a gluon, leading to the formation of a parton shower. This stage of the quark-gluon cascade in $e^+e^-$ annihilation is described in \cite{Gio}. The multiplicity distribution in this cascade, formed by a quark shower, corresponds to NBD. The second correlation moment $f_2$ for the $qg$-cascade takes only positive values.

As a result of fission, the energy of quarks and gluons in the cascade stage decreases, and perturbation theory of QCD is no longer applicable in this region. The parton system undergoes a hadronization stage, which is usually described phenomenologically. In accordance with the behavior of $f_2$, we chose a Bernoulli or binomial distribution for quark and gluon hadronization
with negative $f_2$ as most suitable
\begin{equation}
	\label{eq1}
	P_n^h = \binom{N_p}{n} \left ( \frac{\overline n_p^h}{N_p}\right )\left(1- \frac{\overline n_p^h}{N_p} \right )^{N_p-n},
\end{equation}
where index $p$ corresponds to $q$ (quark) or $g$ (gluon), $\binom{N_p}{n}$ is the binomial coefficient, $\overline n_p^h$ and $N_p$ determine the average and maximum possible number of hadrons formed from one parton $p$ ($q$ or $g$) at the hadronization stage.
We justified this choice by arguing that at low energies, the quark-gluon cascade is suppressed, and the hadronization stage predominates. The second correlation moment $f_2$ for (\ref{eq1}) is always negative
\begin{equation}
	\label{eq01}	
	f_2 = - \frac{{\overline n_p}^2}{N_p} < 0.
\end{equation}
According to the binomial law (\ref{eq1}) chosen on the basis of experimental data \cite{Rush}, 
the probabilities of a single hadron being created from a parton (a quark or a gluon) is equal to $\overline n ^h_p/ N_p$ ($p$ = $q$, $g$)
We suggest that these probabilities are comparable. So, we can introduce additional parameter $\alpha $ and express the gluon  parameters of hadronization through the quark ones
$ \overline n^h_g = \alpha \overline n^h$ and $N_g = \alpha N$,
where $N = N_q$ (remove the index $q$).

Multiplicity distribution at the first stage of the quark-gluon cascade (negative binomial distribution, NBD) is equal to
\begin{equation}
	\label{eq8}
	P_m^q =\frac{k_p(k_p+1)\dots (k_p+m-1)}{m!}\left ( \frac {\overline m}{\overline m +k_p}\right )^m \left (\frac{k_p}{\overline m +k_p}\right )^{k_p},
\end{equation}
where the parameter $k_p$ is determined by the ratio of probabilities of two elementary events (quark bremsstrahlung to gluon splitting) \cite{Gio}, $\overline m$ is the average multiplicity of gluons.

Next, we perform a two-stage convolution, assuming soft decoloration of partons. The combination of these two stages can be written in the following form
\begin{equation}
	\label{eq19}
	P_n(s) = \sum _{m=0}^{M_g} P_m^q \binom{(2+\alpha m)N}{n}
	\left (\frac{\overline n ^h}{N}\right ) ^n \left ( 1-\frac{\overline n^h}{N}\right )^{(2+\alpha m)N-n},
\end{equation}
where we are limited in summation (\ref{eq19}) to a finite number of active gluons ($M_g$). We call a gluon active if it transforms into hadrons during the second stage.

The second correlation moment computed for the final distribution 
\begin{equation}
	\label{eq13}	
	f_2 =  \left[\alpha ^2 \frac {\overline m ^2}{k_p}+\alpha ^2 \overline m - \frac {2+\alpha \overline m}{N}\right ](\overline n^h)^2.
\end{equation} 
takes negative values at low average multiplicity of gluons, $\overline m$, and becomes positive with growth of energy \cite{GDM1, TSM,Arch}. The parameter $\alpha $, equal to the ratio of hadronization parameters ($\overline n^h$) of the gluon to quark, turned out to be less than unity, which indicates on average that a gluon jet is softer than a quark jet. Parameters $k_p$ and $N$ are greater than unite and changing slightly.

The TSM, developed to describe multiplicity distribution in $e^+e^-$ annihilation, agrees well with data over a wide energy range from $\sim $ 9 up to $\sim $ 200 GeV \cite{Arch}. The main results obtained from analyzing the behavior of our model parameters with energy \cite{Arch} indicate that below 10 GeV, hadron production only occurs due to quark-bremsstrahlung and the two initial quarks of the pair. At 14 GeV, active gluons are almost absent; the pair of heavy quarks, $b\bar b$, is responsible for hadron production. However, their formation threshold has already been passed. They retain their energy, preventing the emission of energetic gluons. 

The quark-gluon cascade then develops quite actively. The average gluon multiplicity $\overline m$ at its end reaches several dozen at energies above 100 GeV. It increases with energy not smoothly, but in leaps and bounds, maintaining this trend.
That behavior may be due to the formation of intermediate quark-gluon topologies determined by resonant states, which can emerge at certain energies of colliding leptons. Energy scanning for these interactions, as in the case of relativistic ions, has not been conducted. However, the observed absence of gluons at 14 GeV and the formation of three-pion clusters in proton-antiproton annihilation through the three intermediate charged quark topologies \cite{NPCS24} may indicate the need for performing such measurements. 

In the quark-gluon cascade, active gluons arise from q-bremsstrahlung approximately five times more often than their fission occurs.  This is indicated by the parameter $k_p$, which is defined as the ratio of their probabilities \cite{Arch}. It is maintained throughout the entire energy region.

The hadronization stage gave us a surprise. In TSM, the average number of hadrons formed from a quark during the hadronization stage, $\overline n^h_q$, was determined directly from the fitting. Its values fluctuated around 5, with deviations of 2 units. Recalculating this parameter for gluons, $\overline n^h_g$ revealed a nearly constant value close to unity. Moreover, it took a value slightly less than unity up to energy of 91.4 GeV (the $Z^0$ boson region), and demonstrated a small excess over unity with a weak growth with increasing energy \cite{Arch}.

Two main mechanisms of hadronization are known. Fragmentation mechanism occurs in  $e^+e^-$ annihilation in a vacuum, while recombination occurs in a dense nuclear (gluonic) medium, observed in collisions of relativistic heavy ions \cite{Muel}.
At low energy, hadronization occurs in vacuum, the sources of secondary particles are active gluons. 

The obtained value of the gluon parameter, close to unity, supports the hypothesis of local parton-hadron duality \cite{QCD1}, where one gluon fragments into a single hadron. As the energy of these gluons increases, the number of $q\bar q$ pairs from them also grows, the medium becomes slightly denser, and the probability of a hadron forming from this medium goes up.

\section{Gluon Dominance Model and proton interactions} 
Before performing an experiment to search for collective phenomena in high multiplicity region of proton-proton interactions at the U-70 accelerator (Protvino) our SVD-2 Collaboration carried out Monte Carlo simulations \cite{Mirab}. These results showed that the topological cross sections are underestimated by three orders of magnitude at the maximum multiplicity $n_{ch}$ = 18, registered at the Mirabelle bubble chamber at 70 GeV/c-proton beam \cite{LHEP}.

To predict the behavior of topological cross sections before carrying out our experiment with 50 GeV/c proton beams at the hydrogen target, it was decided to modify the TSM for $pp$ collisions.

At that time, the proton's structure was known to consist of valence quarks. At the same time, QCD allows for the formation of gluons in high-energy proton collisions. The modification involved taking into account three pairs of valence quarks and a certain number of active gluons, which could, through elementary QCD events, form a quark-gluon cascade and then fragment into hadrons. The description of quark and gluon jets was taken from the TSM. Hadronization was assumed to be described by a binomial law with the same parameters. Universality of this mechanism was beyond doubt. It was also confirmed in the three-gluon decay of the heavy quarkonium, upsilon \cite{Tomsk}. Gluon jets are described by the conventional Furry distribution \cite{Gio}
\begin{equation}
	\label{eq9}
	P_m^g =\frac{1}{\overline m}\left ( 1-\frac{1}{\overline m}\right )^{m-1}.
\end{equation}

Including three pairs of valence quarks into $qg$-cascade showed that the parameter of hadronization for gluon, $\overline n^h_g$ took value significantly less than 1 ($\sim 10^{-3}$). It contradicted the $e^+e^-$-annihilation results. 
The  participation of all six valence quarks in the interaction seemed extremely rare, so their number was reduced to two pairs. However, this did not result in the growth of a gluon parameter. Another quark pair was then excluded, but everything remained unchanged. The hypothesis of universal hadronization did not hold. Ultimately, all valence quarks were eliminated from the quark-gluon cascade formation region. Active gluons remained the sources of secondary hadrons. Their gluon hadronization parameter, however, equaled unity and even slightly exceeded it. Attempts to reduce its value to unity through fitting failed \cite{GDM2}.

Thus, the modification of the TSM showed that in proton collisions, the sources of secondary hadrons are active gluons, while the colliding protons remain the leading particles. Moreover, charge exchange can occur with a probability of about 50$\%$ \cite{Egle}, which is consistent with experimental estimates \cite{Per}.

The excess of this parameter for the gluon over unity indicates a change in the hadronization mechanism from fragmentation in $e^+e^-$ annihilation  to recombination in proton and ion collisions occurring in a dense partonic medium, as proposed by the head of BNL's theoretical department B.~Muller \cite{Muel}.
The active role of gluons in the process of multiparticle production allowed the TSM to be renamed the gluon dominance model (GDM) \cite{GDM3}.

The description of multiplicity distributions in proton collisions excludes valence quarks from the participation in parton branching. That means preserving them in the leading particles, despite their loss of kinetic energy spent on the creation of secondary particles. Their birth occurs due to active gluons \cite{GDM4}.

The basic expressions derived in GDM for multiplicity distributions of hadrons in proton-proton collisions may be chosen in two ways. Both cases lead to essentially identical results \cite{ActProb_2003,Part_I,Part_II}. In the first case, the multiparticle production occurs according to the following scenario. At the moment of collision several active gluons emerge from the gluon structure. It may be a baryon-junction, whose kinetic energy was converted into the internal one of this structure during the collision. Their appearance is most likely random; their number depends on the type of collisions (bigger in central or less in peripheral).

This random process is described by a Poisson distribution with an average gluon multiplicity $\overline k$
\begin{equation}
	\label{eq10}
	P_k =\frac {{\overline k}^k e^{-\overline k}}{k!}.
\end{equation}
These $k$ gluons can give branching that we describe by Furry distribution. The generating function for such fission $Q^g(z)$ has the form
\begin{equation}
	\label{eq21}
Q^g(z) = \sum _{k=1}^{MK} \frac{\overline k ^k e^{-\overline k}}{k!} [Q^g_1(z)]^k,
\end{equation}
where $Q^g_1(z) = z/[\overline m - (\overline m -1)z]$ is the generating function for Furry distribution of the single gluon, $\overline m$ is the average number of gluons produced by splitting of one among the $k$ initial ones. 

The gluon multiplicity distribution before hadronization is determined from this generating function
\begin{equation}
	\label{eq22}
P_l^g = \frac{1}{l!}\frac{d^l}{dz^l}Q^g(z) |_{z=0}.
\end{equation}
This distribution is equal to
\begin{equation}
		\label{eq23}
	P^g_l = \sum_{k=1}^{MK}\frac{{\overline k}^kexp(-\overline k)}{k!}
	\frac{(l-1)!}{(k-1)!(l-k)!}\frac{1}{{\overline m}^k}\left(1-\frac{1}{\overline m}\right )^{l-k}.
\end{equation}
In summation over k, the choice of the upper value of MK depends on the centrality of the collision, and MG on the registered multiplicity (at low value, we do not register hadrons arising from splitting gluons).Their total average number before hadronization is equal to $\overline l$ = $\overline k \overline m$. 

The convolution of the gluon stage  and hadronization in the language of generating functions is written as
\begin{equation}
		\label{eq24}
	Q(z) = \sum_{k=1}^{MK}\frac{{\overline k}^kexp(-\overline k)}{k!}
	\sum^{MG}_{l=k} \frac{(l-1)!}{(k-1)!(l-k)!}\frac{1}{{\overline m}^k}\left(1-\frac{1}{\overline m}\right )^{l-k}\left [ 1 + \frac{{\overline n_g}^h}{N_g}(z-1)\right ]^{lN_g}.
\end{equation}
The expression used for comparison with the experimental data is equal to 
\begin{equation}
	\label{eq25}
P_n(s) = \Omega \sum _{k=1}^{MK} \frac{{\overline k}^kexp(-\overline k)}{k!{\overline m}^k}  \sum _{l=k}^{MG}
	\frac{(l-1)!}{(k-1)!(l-k)!} \binom{lN_g}{n-2}\left (\frac{{\overline n_g}^h}{N_g} \right )^{n-2}\left (1-\frac{{\overline n_g}^h}{N_g}\right )^{lN_g-(n-2)},
\end{equation}
here $\binom{lN_g}{n-2}$ is the binomial coefficient, $\Omega $ is the normalization factor.

Comparison of this expression with experimental distributions showed that gluons from the cascade can split indefinitely. However, only a fraction of them undergoes hadronization. To this end, a parameter $\delta $ was introduced. We used instead of $l$, the product $\delta l$
defining the number of active gluons
\begin{equation}
	\label{eq26}
	P_n(s) = \Omega \sum _{k=1}^{MK}  \frac{{\overline k}^kexp(-\overline k)}{k! {\overline m}^k} \sum _{l=k}^{MG}
	\frac{(l-1)!}{(k-1)!(l-k)!}  \binom{\delta lN_g}{n-2}\left (\frac{{\overline n_g}^h}{N_g} \right )^{n-2}\left (1-\frac{{\overline n_g}^h}{N_g}\right )^{\delta lN_g-(n-2)}.
\end{equation}
The fitting estimate of $\delta $ turned out to be about 0.47 \cite{ActProb_2003, Part_II}, close to 0.5 (theoretical value obtained by A.~H. Mueller \cite{AH_Mu}).

\begin{figure}[H] 
	\leavevmode
	\centering
	\includegraphics[angle=0, width=0.45\textwidth]{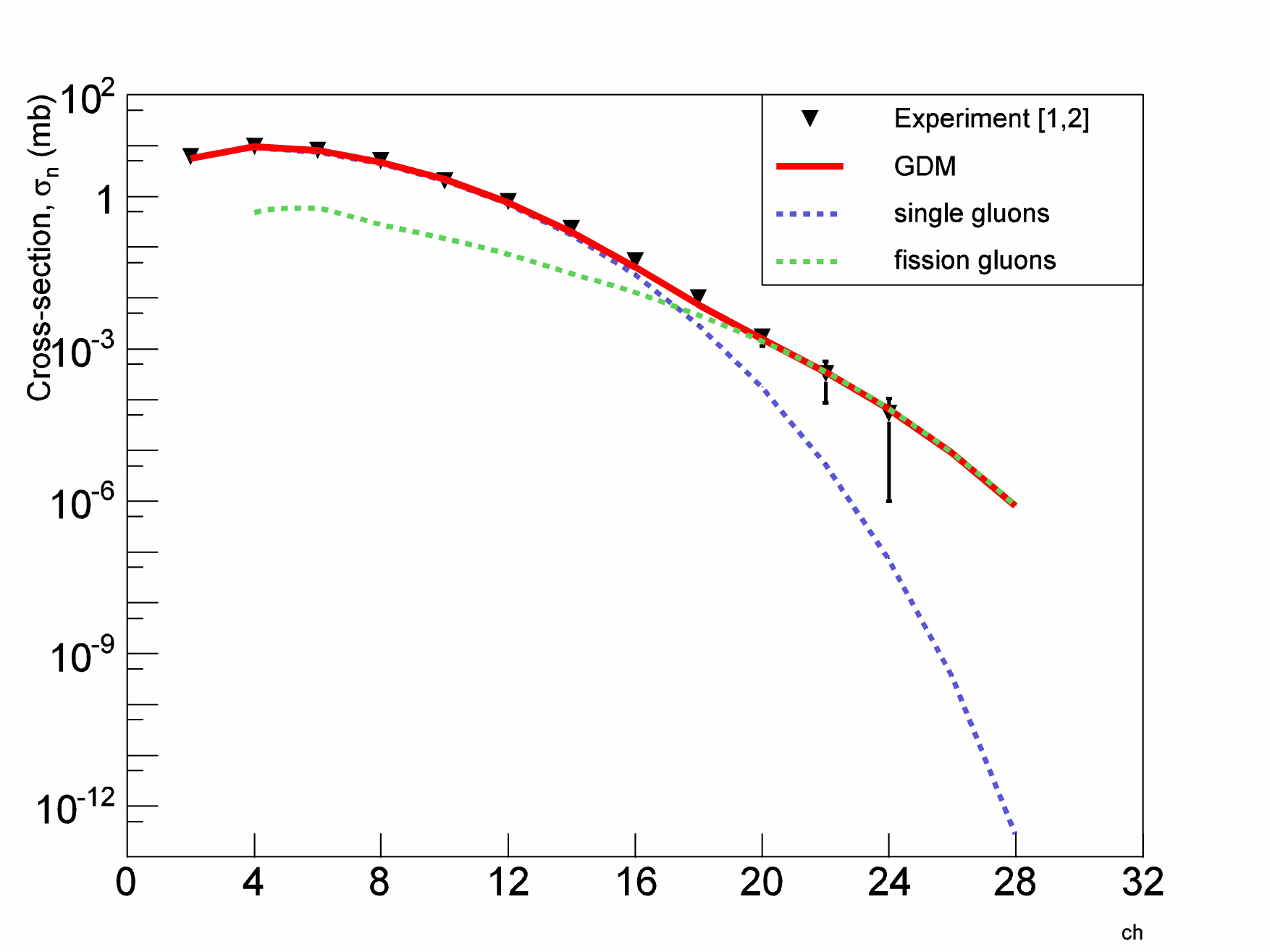}
	\includegraphics[angle=0, width=0.46\textwidth]{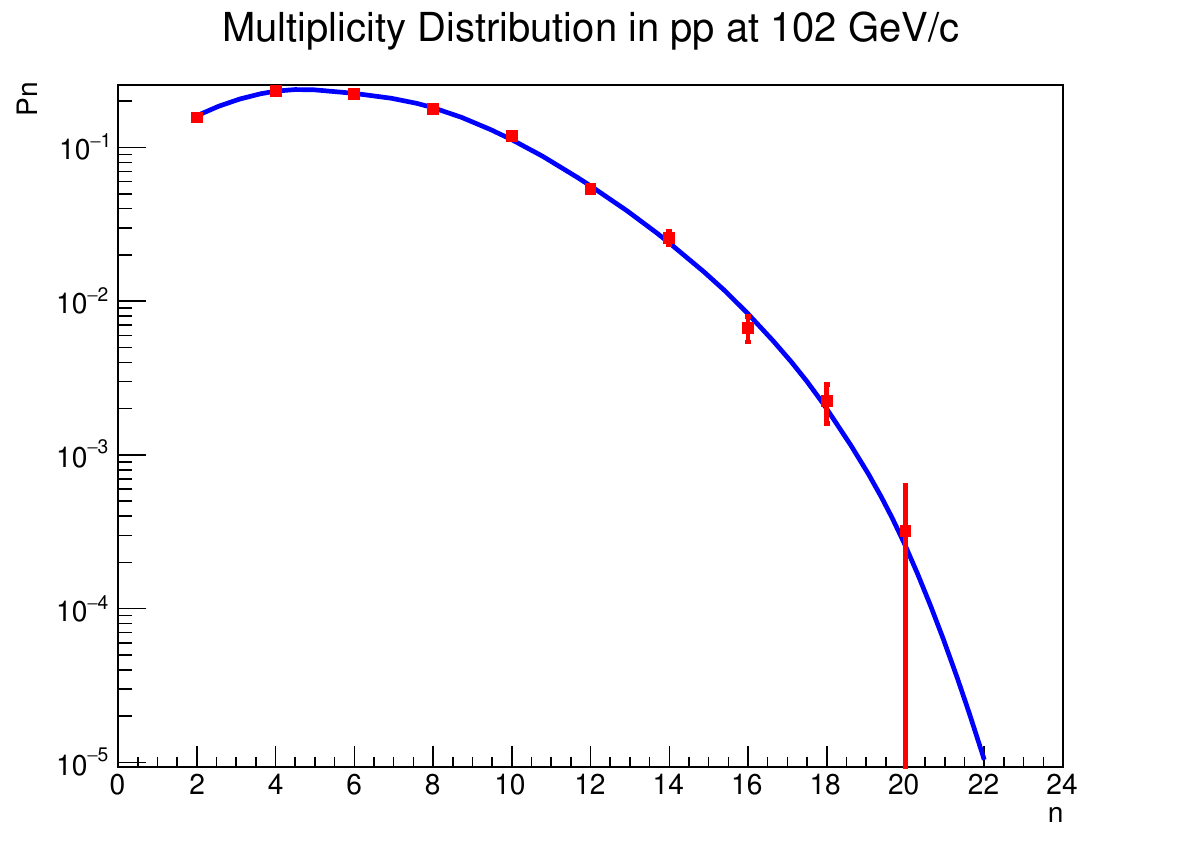}
	\caption{(Left) Description of topological cross sections, $\sigma _n$, in $pp$ interactions at 50 GeV/$c$ \cite{LHEP}. A red curve is a superposition of two contributions: single (a blue curve) and splitting gluons (a green curve) in GDM \cite {GDM3}. (Right) the description of experimental multiplicity distribution at 102 GeV/$c$ \cite {102}  by GDM.} 
	\label{fig17}
\end{figure}

\begin{figure}[H] 
	\leavevmode
	\centering
	\includegraphics[angle=0, width=0.46\textwidth]{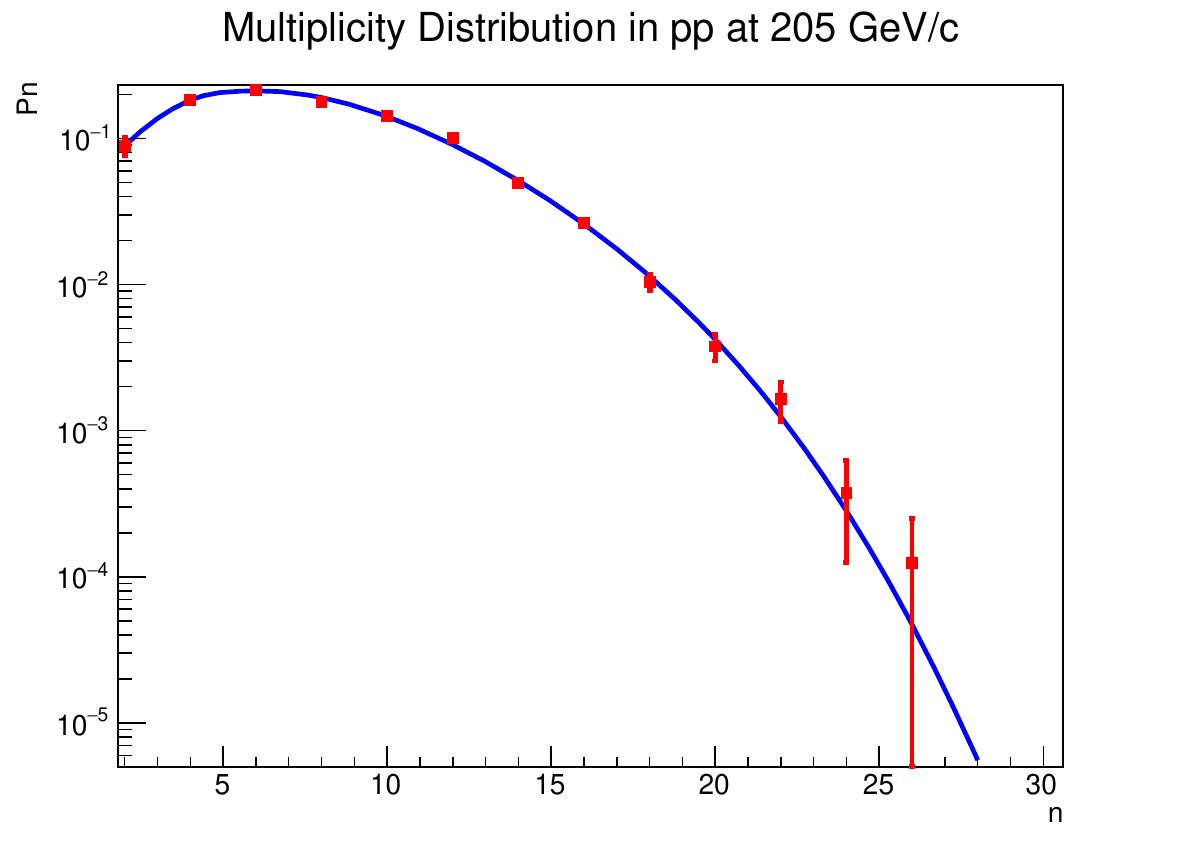}
	\includegraphics[angle=0, width=0.46\textwidth]{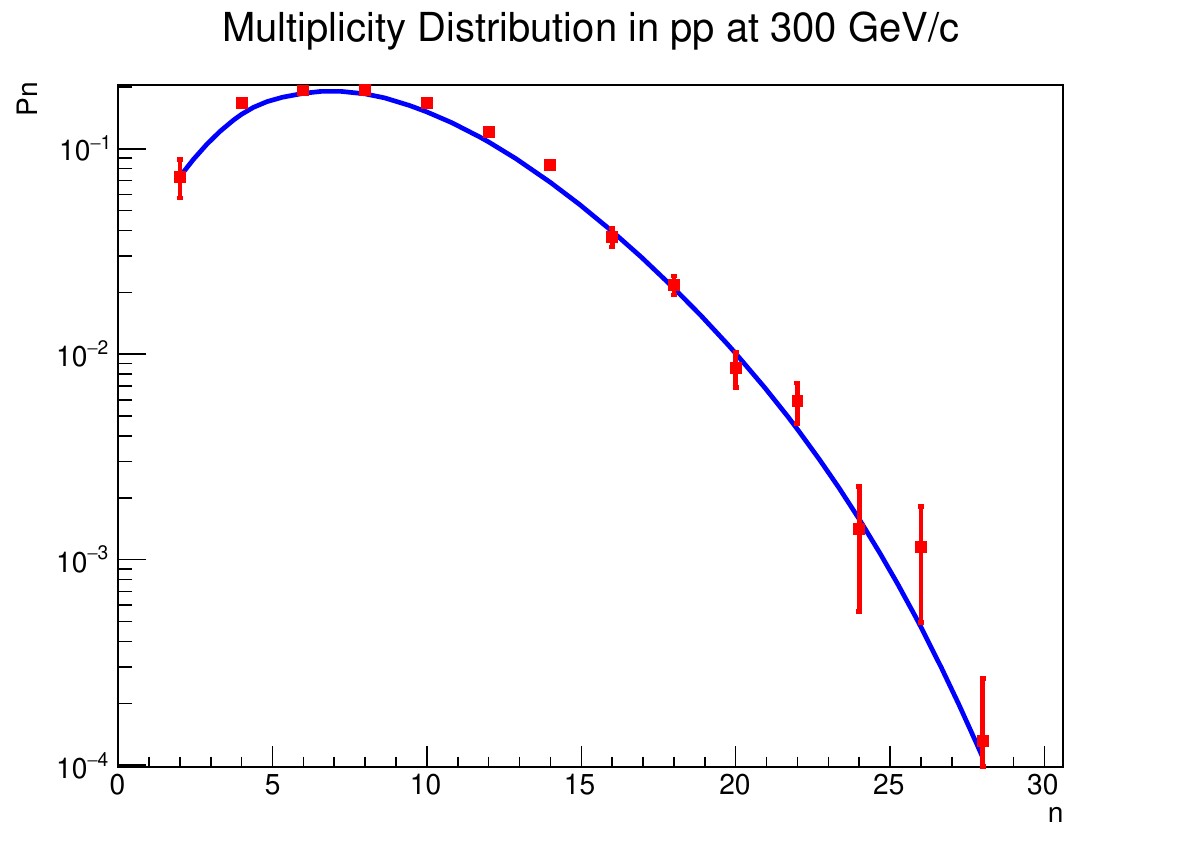}
	\caption{The description of experimental multiplicity distribution (left) at 205 GeV/$c$ \cite {205} and (right) at 300 GeV/$c$ \cite{300}  by GDM.} 
	\label{fig3}
\end{figure}

\begin{figure}[H] 
	\leavevmode
	\centering
	\includegraphics[angle=0, width=0.46\textwidth]{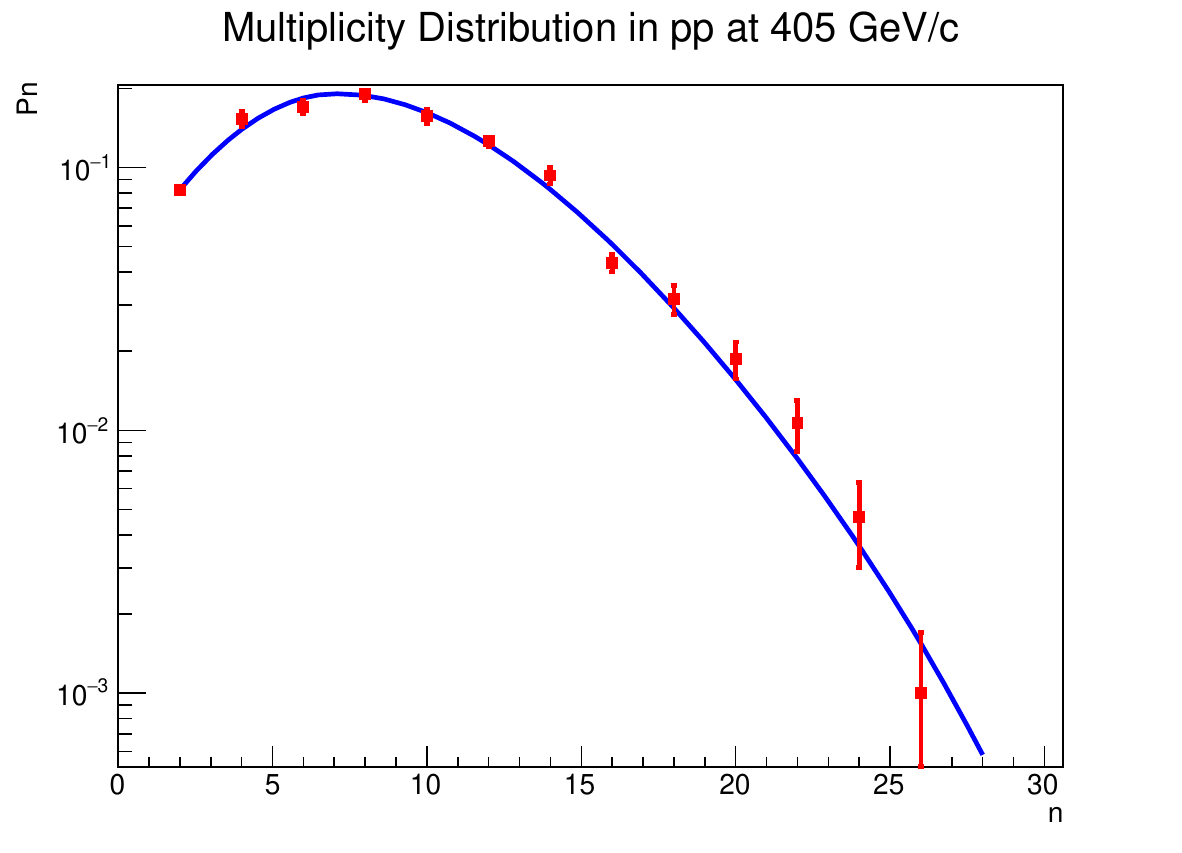}
	\includegraphics[angle=0, width=0.46\textwidth]{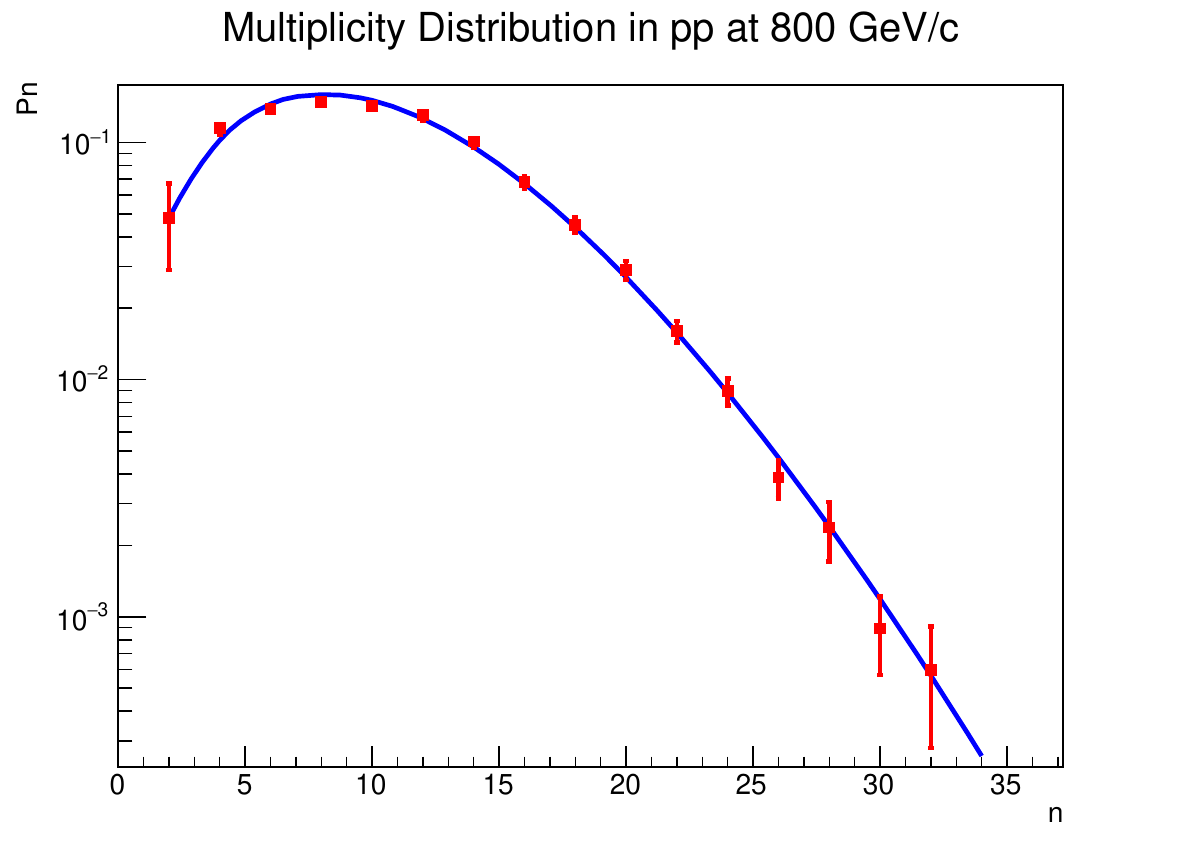}
	\caption{The description of experimental multiplicity distribution (left) at 405 GeV/$c$ \cite {405} and (right) at 800 GeV/$c$ \cite{800}  by GDM. } 
	\label{fig4}
\end{figure}

GDM describes experimental multiplicity distributions at 50 GeV/$c$ (Fig. \ref {fig17}, on the left), at 102  GeV/$c$ (Fig. \ref {fig17}, on the right), at 205 GeV/$c$ (Fig. \ref {fig3}, on the left), at 300 GeV/$c$ (Fig. \ref {fig3}, on the right), at 405 GeV/$c$ (Fig. \ref {fig4}, on the left), and 800 GeV/$c$ (Fig. \ref {fig4}, on the right), and at 62 GeV \cite{ActProb_2003,Part_II} (ISR data \cite{ISR}),  well. These data are primarily limited by low multiplicity within the average value. U-70 experiment demonstrated that, to reconcile the high-multiplicity region, gluon splitting is responsible for it and must be taken into account. The number of active gluons is low. Their maximum at 50 GeV does not exceed 6-7. However, unlike $e^+e^-$ annihilation, the hadronization parameter ${\overline n}^h$ takes on value greater than unity. This indicates a change in the hadronization mechanism, which occurs in a dense gluon medium rather than in a vacuum. It varies from 1.5 to 3.3 in the studied region.


A comparison of the expression (\ref{eq26}) with data showed that gluon branching manifests itself only in the high-multiplicity region.  Data at 102, 205, 300, 405, 800 GeV  \cite{102,205,300,405,800}  were measured with limited statistics . Those rare (high-multiplicity) events were not detected. This allows us to simplify GDM by eliminating gluon splitting and to use the formula
\begin{equation}
	\label{eq27}
	P_n(s) = \Omega \sum _{k=1}^{MK}  \frac{{\overline k}^kexp(-\overline k)}{k!}  \binom{kN_g}{n-2}\left (\frac{{\overline n_g}^h}{N_g} \right )^{n-2}\left (1-\frac{{\overline n_g}^h}{N_g}\right )^{kN_g-(n-2)}.
\end{equation}
The gluon parameters and the maximal number of active gluons $MK$ before hadronization remain close in both methods.

\section{GDM explains QGP formation as fusion of gluon jets}
This model can be modified to study multiple production in collisions of both light and heavy ions. In proton interactions, we are dealing with active gluons, the number of which can vary between 1 and $MK$ (selected during fitting). When moving to ions, the problem is complicated by the presence of multiple nucleons. Those participating in the interaction emit active gluons due to the baryon stopping. Depending on centrality, the possible number of gluons in (\ref{eq26}) will vary slightly, but within a certain interval, for example, from 6 to 10 or even narrower.

The appearance of gluon jets precedes the formation of quark-gluon plasma in relativistic ion collisions. In $AA$ interactions , the deceleration of baryon junctions (stopping) results in the conversion of kinetic energy into internal. This promotes the emergence of active gluons, which form jets through splitting. The number of such jets depends not only on the size and energy of the colliding particles, but also on the centrality of collisions. 

When relativistic heavy ions cross, active gluons from baryon-junctions (their sizes increase with heating) can occur. This hot system expands transversely, where the pressure created by ion compression is lower. Split gluons at the end of branching decay into a large number of quark-antiquark pairs, which combine to form mesons or baryons. A system of three quarks (antiquarks) is linked by a new baryon-junction, consisted of massive gluons. A meson is formed from a suitable quark-antiquark pair, bound by gluons from the same surrounding medium. 

Newly born secondary hadrons leave the region of their formation with an excess of internal energy. They release it through re-emission at the quark level during the process of Compton scattering: $q + g \to q + \gamma $. An excess yield of those soft photons (with energy less than 50 MeV) has been observed experimentally in hadron collisions at various energies. This phenomenon remains mysterious and unexplained. The region of their emission lies beyond the hadronization \cite{GDM3,GDM4,SP}.

To decolorize a quark, it's not necessary to capture an antiquark from the vacuum. Combinatorial permutations of numerous quark-antiquark pairs, emerging from gluons at the end of their fission, lead to the formation of baryons and mesons. This process occurs randomly with the formation of colorless hadrons.

The newly coined term, quark-gluon plasma droplet, seems natural in this approach. Central collisions of nuclei such as oxygen, neon, and even lithium can produce multiple active gluons, which merge into a hot, strongly interacting gluon medium reminiscent of the QGP observed at RHIC.

At relativistic energies, the number of active gluons or gluon jets increases with the centrality and size of the colliding nuclei. These jets merge into a continuous 
gluon mass. This mass occupies more volume in the case of collisions of heavier nuclei; unlike lighter, the resulting mass is smaller. Thus, the formation of different number of gluon jets leads to the appearance of QGP in different volumes, including QGP droplets. 

Fig. 2 in \cite{Jun4} showcases the yields of net-baryons in Cu+Cu and Au+Au collisions for the same  $<N_\text {part}>$. The authors propose an explanation for the enhanced yield for light ions compared to heavy ones.  It is based on the different thicknesses of the ion overlap region. They believe that it is larger in copper collisions. However, another explanation is also possible. In the case of Cu, whose nucleus is smaller than that of Au, gluon jets with the same energy travel a greater distance in the larger nucleus, Au, losing energy in splitting. Active gluons in Cu, with the same energy, travel a shorter distance in the smaller nucleus, remaining more energetic before hadronization and producing more particles.

At present, JINR is building the NICA collider, where heavy ions, polarized protons and deuterons will be accelerated. Ion collisions will be performed at the MPD facility, and polarized particles at the SPD. We propose to include in its physics program the study of multiparticle production in proton collisions, started at IHEP at the SVD-2 facility, which will be able to register rare events with high multiplicity.

The phenomenological model, GDM will contribute to a more profound study of the gluon structure of the nucleon. One of the important physical problems included in the SPD program is the study of the gluon component of the proton and neutron (in the deuteron) \cite{BE,Leader,TDR}. It should be noted that the physics program planned for the future electron-ion collider (EIC) at BNL is also aimed at clarifying the role of gluons in the formation of visible baryonic matter in the universe \cite{eRHIC}.

\section{Conclusion}
In this paper we have shown that GDM can describe multiplicicty distributions for different processes by a two-stage scheme based on QCD and phenomenological hadronization. They unite $e^+e^-$ and $p\bar p$ annihilation, proton collisions, and decays of heavy quarkonia. The phenomenological scheme of hadronization turned out to be universal for all these interactions. It confirms the change of hadronization mechanisms from fragmentation in $e^+e^-$-annihilation (vacuum) to recombination ($qg$-medium) hadron collisions.

GDM explains the production of secondary particles by active gluons, leaving valence quarks as observers in the leading particles (protons), which emphasizes the important role of the gluon component of the proton. Moreover, process of active gluon fission is also the source of high multiplicity. These and other results obtained in GDM are causing increased interest in multiparticle production.

The authors express their sincere gratitude to SVD-2 Collaboration for their significant contribution to multiparticle production study and the implementation of main tasks at the Thermalization project. We also hope that the study of multiparticle production will be continued in the SPD project, since it will have significantly greater capabilities for this.
%%%%%%%%%%%%%%%%%%%%%%%%%%%%%%%%%%%%%%%%%%%%%%%%%%%%%%%%%%%%%%%%%%%%%%%
\begin{center}
	
\end{center}

\label{last}
\end{document}